\documentclass[acmsmall,screen,nonacm]{acmart}
\setcopyright{none}
\usepackage{tabularx}
\usepackage{array}
\usepackage{pgfplots}
\pgfplotsset{compat=1.18}
\usetikzlibrary{patterns}
\definecolor{mitncKeep}{HTML}{257DE0}
\definecolor{mitncRoute}{HTML}{F47230}
\definecolor{mitncMove}{HTML}{00B894}
\newcolumntype{Y}{>{\raggedright\arraybackslash}X}
\title[The Impact of the MIT + NO CLAUDE License]{The Impact of the MIT + NO CLAUDE License}
\author{Genliang Zhu}
\affiliation{\institution{Accentrust}\city{Vancouver}\country{Canada}}
\affiliation{\institution{Georgia Institute of Technology}\department{School of Computer Science}\city{Atlanta}\state{Georgia}\country{USA}}
\email{sebby@gatech.edu}
\author{Ziyuan Wang}
\affiliation{\institution{Duke University}\city{Durham}\state{North Carolina}\country{USA}}
\email{ziyuan.wang@ieee.org}
\author{Xiaobo Chen}
\affiliation{\institution{University of Massachusetts Amherst}\city{Amherst}\state{Massachusetts}\country{USA}}
\email{xchen@umass.edu}
\author{Chu Wang}
\affiliation{\institution{Accentrust}\city{Vancouver}\country{Canada}}
\affiliation{\institution{University of Illinois Urbana-Champaign}\city{Urbana}\state{Illinois}\country{USA}}
\email{wallywang@ieee.org}
\authorsaddresses{Author email addresses: Genliang Zhu, \texttt{sebby@gatech.edu}; Ziyuan Wang, \texttt{ziyuan.wang@ieee.org}; Xiaobo Chen, \texttt{xchen@umass.edu}; and Chu Wang, \texttt{wallywang@ieee.org}. Correspondence: \texttt{research@accentrust.com}.}

\begin{abstract}
Can a software license that singles out one AI provider change what enterprises buy? We examine the MIT + NO CLAUDE License (MITNC-1.0) against standard MIT, public procurement and governance documents, nine earlier restrictive licenses, Anthropic's commercial terms, statutes and court decisions, and the routes through which Claude is offered. The license withholds a grant from a named provider without stopping independent customers from choosing Claude for their own purposes, but it names Claude Code, and whether buyers read that exclusion narrowly or broadly decides how far categorical treatment can reach. Our central argument is that the effect on Claude's enterprise customers depends on scale. While few of the components a firm relies on carry the license, buyers can replace a component, obtain an exception or approve a bounded use, and the effect on Claude is likely limited. If the license is widely adopted, or standardized into scanner rules and internal policies, the same constraints recur across development and research portfolios; beyond a threshold, routing work away from Claude or leaving it becomes cheaper, and the impact on Claude could be major. A cost model links adoption and categorical treatment to these thresholds. In a snapshot four days after release, adoption was concentrated in small and relicensed projects, and registry packages declaring the license had at most a few thousand weekly downloads where data were available. Because foundation and distribution rules limit adoption by core infrastructure, we hypothesize that a major impact would come through standardization before adoption, and name signposts to test this. Procurement rules apply to the label regardless of jurisdiction, while the legal weight of the training channel varies. We specify studies to test each channel and extend the model to a hypothetical version that also names OpenAI.
\end{abstract}
\begin{document}
\maketitle
\section{Introduction}
Consider a vendor bidding to supply a document converter. The buyer requires the right to turn maintenance over to any supplier and furnish that supplier the source code. The converter runs offline. Under standard MIT, the vendor can point to a grant that does not distinguish recipients. Under MITNC-1.0, it cannot promise the same freedom solely on the strength of the upstream license. The difference matters before anyone sends a prompt to a model. Now consider an independent engineer using a hosted assistant to diagnose a build failure for her own employer. She can reproduce it using a compiler version and an error number without transmitting any covered code. Calling both situations a Claude ban would miss the purchasing constraint in the first and invent a transfer in the second.

Anthropic, PBC is the named company; Claude is a product family. MITNC is not a shorthand for non-commercial MIT. The grant permits a non-excluded recipient to sell copies subject to its conditions, while Section 2 withholds rights from specified actors and systems \cite{mitnc}. The publisher presents the license as a response to Anthropic's announcement concerning safeguards for some AI research \cite{readme,safeguards}. These are the parties' stated positions. Neither establishes that a buyer canceled a contract or that the company wanted a particular work.

We ask what changes on the face of the license relative to MIT, where enterprise procurement introduces additional constraints, and through what channels those constraints could affect Anthropic. One distinction matters across all three questions: a buyer can drop the component to keep Claude or keep the component and move one workload away from Claude. Counting both as lost business for the same party would reverse the interpretation of one outcome.

Our central argument is conditional on scale. When only a few of the components a firm relies on carry MITNC, the constraints it creates are local: a buyer can replace a component, request an exception or approve a bounded use, at a cost that is small relative to the value of an established AI tool. The effect on Claude's enterprise customers is then likely limited. If the license is widely adopted, or standardized so that scanners flag it and internal policies treat it categorically, the same constraints recur across a firm's development and research work. Beyond a threshold, routing work away from Claude or leaving it can become cheaper than resolving each case, and the impact on Claude could be major. Section~\ref{sec:portfolio} derives these thresholds and links them to adoption; Section~\ref{sec:precedents} shows why categorical treatment by gatekeepers is plausible and why permissive forks can push in the opposite direction. Snapshots taken four days after release are consistent with the first regime. Two features of the text sharpen the argument. The license names Claude Code, so whether buyers read its exclusion narrowly or broadly decides how far categorical treatment can reach; and its legal weight differs by jurisdiction, while procurement rules apply to the label regardless (Section~\ref{sec:mit}). Section~\ref{sec:portfolio} states as a testable hypothesis that the second regime, if it comes, will arrive through such standardization before adoption by core infrastructure, and lists the signposts that would show it.

\section{Methods and evidence}
We use a comparative document analysis. The primary object is the upstream license at revision \texttt{5230ebd} \cite{mitnc}; the comparator is standard MIT \cite{mit}. For each operative clause we identify the actor, artifact, act, beneficiary, consequence asserted by the text, and fact needed to apply it. Paired examples vary one of these facts while holding the component fixed. Each analytical example isolates one fact; none reports a customer incident or a legal holding.

We purposively selected four public documents representing different decisions: Google's third-party code policy, GitLab's dependency approval procedure, Snowflake's professional services purchasing terms, and the Digital Public Goods Toolkit's procurement guidance \cite{google,gitlab,snowflake,unicef}. Inclusion required an identifiable publisher, a decision rule, and a defined scope. Two concern engineering, one is a buyer's contract form, and one is guidance rather than an executed tender. Treating these documents as four observations of purchasing behavior would conflate rules with outcomes. We read Anthropic's commercial terms alongside its retention guidance because training and storage are different activities \cite{terms,retention}. Section~\ref{sec:precedents} adds nine earlier restrictive licenses and relicensing episodes, selected as described there. We also took a snapshot of adoption with GitHub's code search and GraphQL interfaces (Section~\ref{sec:portfolio}). A second snapshot checked package manifests and the npm, PyPI and crates.io registries for packages that declare the license, and a third recorded GitHub-wide file counts for the license title and identifiers; the queries, raw results and scripts accompany this paper as supplementary files. We also read the statutes, court decisions and government guidance that bear on the reservation, and the documentation of the routes through which Claude is offered.

The procurement unit is one buyer deciding on a specified release for a specified use. The provider unit is a candidate input, a routed workload, or an account, depending on the question. We distinguish documentary observations, deductions conditional on stated facts, and hypotheses about behavior. Sources were examined on 23 December 2026, and the text identifies the provision each inference relies on.

\section{What changes relative to MIT?}
\label{sec:mit}
Standard MIT grants rights without a named-party exception and requires preservation of notices \cite{mit}. MITNC keeps much of the permissive vocabulary but changes both the recipients and the conditions under which the work can travel. Its named-group exclusion conflicts with criterion 5 of the Open Source Definition \cite{osd}. Source-available is therefore a more accurate description than open source. That classification alone does not determine whether a buyer can purchase a service containing the component.
\begin{table}[t]
\caption{Decisions introduced by MITNC-1.0. The consequences concern this particular grant.}
\label{tab:clauses}\small
\begin{tabularx}{\linewidth}{@{}p{.18\linewidth}YY@{}}
\toprule Provision & What the text changes & A fact a reviewer needs\\\midrule
Grant; \S2(a) & Recipient, corporate control, agency and beneficiary can matter. & For whom is the contractor acting in this engagement? Who controls the system?\\
\S1; \S2(c) & Specified redistributions and derivatives carry the exclusion. Knowing provision to an excluded party is restricted. & What is conveyed, under which version, to which recipient?\\
\S2(b) & The reservation spans evaluation, dataset construction and other uses, not just training. & Is this particular work actually in the proposed corpus or benchmark?\\
\S2(c) & Public hosting alone is distinguished from pass-through. Independent tool choice does not give the provider rights of its own. & What covered content reaches the provider, for whose purpose, and under which terms?\\
\S2(d); \S3 & Termination, conditional reinstatement, severability and the warranty disclaimer affect remediation and risk allocation. & Was a breach unintentional, and was it cured within 30 days of written notice?\\
\bottomrule\end{tabularx}
\end{table}

\paragraph{Who is excluded?} Section~2(a) excludes Anthropic, PBC; entities that control it, are controlled by it or are under common control with it, where control means more than 50\% of voting interests or the direct power to direct management; personnel acting for them; and any system they own, operate or control, ``to the extent operating for the benefit of'' Anthropic or its affiliates. The list of systems names Claude, Claude Code and the company's crawlers \cite{mitnc}. Section~2(c) then provides that nothing in Section~2 restricts independent licensees from using the work ``with their own chosen tools or services for their own non-Anthropic purposes,'' while giving Anthropic no right to retain, train on or evaluate on it. The two clauses meet at one phrase. On a narrow reading, a coding assistant that processes covered files for a customer operates for that customer, and Section~2(c) leaves the use in place. On a broad reading, every paid use benefits the provider, and the named product is excluded whenever it touches covered code. Section~2(c) points to the narrow reading for independent users, but a reviewer who sees Claude Code named in the exclusion has a reason for caution. A cloud platform that serves Claude is an affiliate only if it meets the control test; whether a model it serves is operated or controlled by Anthropic is a separate question (Section~\ref{sec:procurement}). The text does not settle these questions. Section~\ref{sec:portfolio} shows that how buyers settle them matters as much for Claude as how many projects adopt the license, and gives reasons to expect it to move first.

\paragraph{What is the work?} The text names code, research, prose, configurations, benchmarks and other materials. That enumeration does not establish that every file in an archive, a dependency's original code, a factual result or a later model weight is controlled by one licensor. A reviewer needs the file-level scope, provenance and available permissions. Replacing a license label in a package index cannot supply rights missing in the distribution. SPDX provides for document-specific license references and associated text \cite{spdx}; recording this custom identifier rather than MIT preserves a distinction, but does not by itself settle compatibility.

\paragraph{Some rules decide by the label.} In one common case the answer does not depend on the deployment. GPLv3 forbids imposing ``any further restrictions'' on the rights it grants, and GPLv2 contains an equivalent clause \cite{gpl3,gpl2}. A named-party exclusion is such a restriction, so on the usual reading a single work that combines MITNC-covered code with GPL-covered code cannot be conveyed in a way that satisfies both; GPLv3 adds that a licensee who cannot meet its obligations simultaneously may not convey the work at all. Debian's guidelines require that a license ``must not discriminate against any person or group of persons'' \cite{dfsg}, and the Apache Software Foundation excludes licenses that are not OSD-compliant from its products \cite{asf}. These rules apply to the identifier before anyone asks who will use the software or whether Claude is involved. Where they bind, the remedy is to replace the component; changing the AI provider cures nothing.

\paragraph{Where does the license stop?} The text asserts a reservation for text and data mining. Article 4 of EU Directive 2019/790 concerns lawfully accessible material and expressly provides for reservations in an appropriate manner. Article 3 separately addresses qualifying research organizations and cultural heritage institutions under specified conditions \cite{directive}. A license identifier is not a court ruling on adequate reservation across all channels. Nor does the absence of a grant determine whether a separate license, another permission, or a statutory exception applies. Ownership, notice, jurisdiction and the status of a derivative remain distinct questions. A buyer may decline to warrant a right it cannot document without taking a position on enforceability.

\paragraph{The weight of the reservation differs by jurisdiction.} Under US law a license matters to a use only if that use would otherwise need permission. In \emph{Bartz v.\ Anthropic}, a district court held that using books to train large language models was fair use, while downloading and keeping pirated copies in a central library was not; it also declined to count lost opportunities to license works for training as market harm \cite{bartz}. In \emph{Thomson Reuters v.\ Ross}, another district court rejected fair use for copying headnotes to build a competing legal search tool, noting that only non-generative AI was before it \cite{ross}. Both are first-instance rulings on other facts, and neither concerns code under a named-party license. Japan's Article~30-4 in principle allows exploitation for non-enjoyment purposes such as AI development unless it would unreasonably prejudice the copyright holder; in discussing that proviso, the government's guidance points to technical measures such as robots.txt rather than to license text \cite{japan}. The European Union gives an express reservation the most weight. Article~53(1)(c) of the AI Act requires providers of general-purpose AI models to put in place a policy to comply with Union law on copyright and related rights and, in particular, to identify and comply with, including through state-of-the-art technologies, a reservation of rights expressed under Article~4(3) of the Directive. Under Article~113(b) the obligation has applied since 2~August~2025, while providers of models placed on the market before that date have until 2~August~2027 to comply under Article~111(3) \cite{aiact}; Regulation (EU) 2026/1744, which amended the Act, left these provisions unchanged \cite{aiomnibus}. Anthropic announced in July 2025 that it intended to sign the Commission's General-Purpose AI Code of Practice, whose copyright chapter addresses this obligation, and the Commission lists it among the signatories \cite{anthropiccop,gpaicop}. MITNC describes itself as a machine-readable opt-out under Article~4(3); whether a license file in a repository is an appropriate means of reservation is not settled.

These differences bear on the provider's access to inputs (Section~\ref{sec:anthropic}), not on procurement. A scanner rule or a tender clause applies to the identifier whether or not a court would enforce the reservation, so the enterprise channel can operate even where the training channel is weak.
\section{Earlier restrictive licenses: what do the precedents show?}
\label{sec:precedents}
MITNC is not the first license to withhold rights from some recipients. Earlier instruments narrowed the class of permitted users in four ways: by a condition on use, by naming parties, by excluding a commercial activity, and by a size or competition criterion. Table~\ref{tab:precedents} compares nine instruments and relicensing episodes. Each represents one of these forms and has a public record from the licensor, a foundation or a standards body; press reports were used only to locate those records. The set is purposive: it favors well-documented and contested cases, because those leave the institutional records a comparison needs.

\begin{table}[tbp]
\caption{Nine earlier restrictive licenses and relicensing episodes. ``None located'' means no institutional decision appeared in the sources examined, not that none exists.}
\label{tab:precedents}\footnotesize
\setlength{\tabcolsep}{4pt}
\begin{tabularx}{\linewidth}{@{}>{\raggedright\arraybackslash}p{.15\linewidth}YYY@{}}
\toprule Instrument & How users are narrowed & Documented response & Contrast with MITNC\\\midrule
JSON License \cite{jsonlicense} & Use: the software ``shall be used for Good, not Evil.'' & Apache moved it to Category X in 2016: not to be included in its products \cite{asf}. & An undefined condition binding every user, ruled on as a license rather than per deployment.\\\addlinespace[2pt]
Hippocratic License 3.0 \cite{hl3} & Use: ethical standards drawn from human-rights instruments, with optional modules such as labor rights. & None located. & Restricts conduct; MITNC excludes by identity, whatever the conduct.\\\addlinespace[2pt]
Lerna, 2018 \cite{lerna} & Name: 16 listed entities, including Microsoft, Amazon and Palantir, over their work with US Immigration and Customs Enforcement. & Quickly retracted after criticism from developers. & Closest precedent for naming parties; withdrawn before any buyer record formed.\\\addlinespace[2pt]
Commons Clause \cite{commonsclause} & Activity: no right to ``Sell'' a product or service whose value derives entirely or substantially from the software. & None located. & Bars one activity for all; MITNC permits sale by non-excluded recipients.\\\addlinespace[2pt]
SSPL; Elastic, 2021 \cite{osisspl,opensearch,elasticagpl} & Activity: conditions on service offerings; Elasticsearch and Kibana moved from Apache 2.0 to the Elastic License or SSPL. & OSI: the SSPL is not open source (OSD criterion~6). OpenSearch forked Apache 2.0 release 7.10.2. Elastic added an AGPL option in 2024. & The fork was possible because earlier releases carried a permissive grant.\\\addlinespace[2pt]
Redis, 2024 \cite{redis,valkey} & Activity: Redis 7.4 onward under RSALv2 or SSPLv1. & Valkey continued from 7.2.4 under BSD-3, backed by AWS, Google Cloud, Oracle, Ericsson and Snap. Redis 8 added an AGPLv3 option. & As above; cloud providers were among the fork's named supporters.\\\addlinespace[2pt]
BSL 1.1; HashiCorp, 2023 \cite{bsl,hashicorpbsl,opentofu} & Activity, time-limited: future releases moved from MPL 2.0 to BSL 1.1, except for competitive offerings; each version converts within four years. & OpenTofu announced a fork of Terraform in August 2023. & Expires by design; MITNC has no change date.\\\addlinespace[2pt]
Llama 2 Community License, 2023 \cite{llama2} & Size and competition: above 700 million monthly active users, a separate license is required; no improving another large language model with Llama materials or outputs. & None located. & Aimed at a few large firms without naming them; an AI developer licensing its own model.\\\addlinespace[2pt]
BigScience OpenRAIL-M, 2022 \cite{openrail} & Use: behavioral-use restrictions that must be embedded in redistribution licenses, including for derivatives. & None located. & Travels with redistribution like MITNC, but targets uses rather than a provider.\\
\bottomrule\end{tabularx}
\end{table}

\paragraph{Gatekeepers rule on the label.} The Apache decision and the OSI statement classify a license without examining any particular deployment \cite{asf,osisspl}. An organization that keeps such a list can exclude a component before anyone asks who will receive it or what material will travel. This is the binding open-source requirement of Section~\ref{sec:procurement}, applied across an institution rather than to one bid. Because MITNC's named-party exclusion conflicts with criterion~5 of the Open Source Definition (Section~\ref{sec:mit}), the same classification step is available to such organizations. As of 23 December 2026, none had published such a decision about MITNC.

\paragraph{Relicensing leaves a fork base; a new license does not.} OpenSearch and Valkey continued from the last release under the earlier permissive license \cite{opensearch,valkey}. HashiCorp's change applied to future releases, and OpenTofu forked the code released before it \cite{hashicorpbsl,opentofu}. In the Valkey case, cloud providers were among the named supporters. A maintained fork lowers the cost of replacing the component for every buyer at once. In the model of Section~\ref{sec:portfolio}, it reduces $a$ and moves $x_{KH}$ to the right: more exposure is needed before routing work away from Claude becomes the cheaper policy. The parallel for MITNC arises only where a project earlier released code under plain MIT. Those releases carry their own grant; whether a later license can affect copies already received is a legal question we do not resolve. A project first released under MITNC offers no such base, and substitutes must be independent implementations.

\paragraph{Restrictions are revisable.} Lerna's exclusion was withdrawn, Elastic and Redis later added an AGPL option alongside their source-available terms, and BSL versions convert by design \cite{lerna,elasticagpl,redis,bsl}. A buyer that expects a restriction to be withdrawn may defer the choice among the policies of Section~\ref{sec:portfolio}; deferral is worth most when withdrawal is likely and renewal is distant. For a provider, a temporary exclusion and a permanent one imply different expected forgone inputs.

\paragraph{Exclusion by name has little track record.} Most instruments in Table~\ref{tab:precedents} define the excluded class by use, activity or size. Lerna is the clearest precedent for naming parties, and it was withdrawn before any procurement record could form. The Llama 2 license shows that a grant can be aimed at a few large firms without naming them, but it was written by an AI developer about its own model, not by a third party about a provider's use of others' work \cite{llama2}. No earlier instrument therefore shows how buyers treat a durable named-party exclusion, and the relicensing episodes restricted an activity rather than an identity. MITNC can supply that missing evidence, which is why Section~\ref{sec:measuring} measures buyer responses directly rather than transferring outcomes from earlier cases.

\section{Enterprise procurement: who makes which decision?}
\label{sec:procurement}
\paragraph{Approval is not rejection.} Google's public third-party code policy describes approval for each usage of an unlisted license. GitLab documents legal approval for unknown or specified higher-risk dependencies before installation, using the proposed use and whether the dependency is vendored as inputs \cite{google,gitlab}. These are reasons a new license might introduce an additional decision even when the eventual answer is yes. Neither publication records a review of MITNC. Recognizing an identifier in a scanner does not put it on an organization's approved list.

\paragraph{An executed promise matters more than a label.} Snowflake's professional services agreement illustrates a different issue: a vendor incorporating covered third-party materials into a deliverable must specify them in the statement of work or obtain prior written consent, and approved items carry documentation obligations. Its definition of open-source software reaches beyond an OSI classification; it also defines copyleft in its own contractual terms \cite{snowflake}. Describing MITNC as source-available therefore does not settle whether the supplier owes disclosure or can satisfy other promises. Conversely, where the buyer already requires disclosure for ordinary MIT, counting the entire cost of producing an inventory as an incremental MITNC cost overstates the difference.

The Digital Public Goods Toolkit recommends procurement terms that preserve open-source deployment, modification and redistribution rights, including for third-party components \cite{unicef}. If a purchaser makes an OSI-conforming grant a binding condition for the offered component, MITNC alone cannot satisfy it. Further review can explain why, but cannot supply the missing rights. If the purchaser instead buys a service on negotiated terms and makes no such demand, the outcome can differ. The guidance binds only the purchasers that adopt it.

\paragraph{A worked B2B purchase.} Suppose an independent payroll integrator offers a hosted service and an on-premises appliance. In the hosted version, the buyer receives reports, not a copy of the engine. Review focuses on who operates the engine, whether covered material reaches a subcontractor, and what the supplier promises about continuity. In the appliance, a copy is delivered. Engineering and legal must identify the bundled files, carry notices with the image, and check whether the promised onward distribution and support rights exist. The appliance can require different terms even when both versions process exactly the same records and neither uses Claude. Merely processing the customer's payroll records also does not place those records under MITNC.

The same buyer may later change managed-service providers or consolidate coding assistants. Approval for a known recipient and route may then need reopening. A small supplier might bear this as unpaid presales work; a large one might amortize it over many deployments. The direction can reverse for a large buyer with a rigid central policy and a small one whose decision maker can approve a bounded use immediately. Record who can authorize an exception rather than treating firm size as a proxy for review burden.

\begin{table}[t]
\caption{Seven procurement scenarios and the next step each implies on the stated facts.}
\label{tab:buyer}\small
\begin{tabularx}{\linewidth}{@{}p{.20\linewidth}YY@{}}
\toprule Transaction & Decisive question & Plausible next step\\\midrule
Internal, offline use & Is the recipient independent, and does policy permit documented source-available terms? & Approve within scope or request an exception. No tool change follows merely from the license name.\\
Hosted service & Does a support or evaluation path carry covered material rather than unrelated customer data? & Document the flow; change that path if the applicable terms require it.\\
OEM or reseller & May the supplier promise every downstream recipient the same rights? & Narrow the promise, obtain distinct rights, or choose another component.\\
Open-source tender & Is an OSI-conforming grant mandatory for this component? & Obtain alternate rights or substitute. Review alone does not cure the mismatch.\\
Independent use of Claude & What is actually sent, for whose benefit, under which product and retention terms? & Distinguish an unrelated diagnostic from a support exchange containing the licensed work.\\
Coding assistant in a repository & Does the assistant read covered files, by which route, under which training terms? & Exclude covered paths or document the route and terms; a broad reading of \S2(a)(iii) calls for a policy decision.\\
Contractor for Anthropic & Is this use on behalf of the excluded entity? & Independent-user reasoning does not apply on those facts; identify another basis or substitute.\\
\bottomrule\end{tabularx}
\end{table}

\paragraph{Coding assistants read what is in the repository.} The independent-use row of Table~\ref{tab:buyer} is easiest when a person decides what to send. Agentic coding assistants read files from the working tree themselves, so a vendored dependency or a copied snippet can reach the provider without anyone choosing to send it. Whether that matters under MITNC depends on the reading of Section~2(a)(iii) discussed in Section~\ref{sec:mit}: under the narrow reading it is the customer's own use; under the broad one, Claude Code is itself an excluded system. Two practical boundaries do not depend on the reading. Claude Code settings accept deny rules, such as \texttt{Read(./.env)}, that stop the assistant reading specified files \cite{claudecode}, and Anthropic states that it does not train generative models on code or prompts sent to Claude Code under commercial terms unless the customer opts in \cite{claudecodedata}. While few components carry the license, a buyer can exclude covered paths and file the training terms at the cost of one rule per repository. If covered code spreads across a firm's repositories, maintaining those rules becomes a recurring burden, and a blanket rule against using Claude on any repository that contains MITNC code becomes the cheaper administrative choice, even though the text does not require it. That is how the categorical share $\kappa$ of Section~\ref{sec:portfolio} can rise.

\paragraph{The route can change who receives the material.} Claude is also offered through cloud platforms and developer tools, and the route changes the answer to a question in Table~\ref{tab:clauses}: what covered content reaches the provider? Amazon Bedrock states that model providers have no access to Bedrock logs or to customer prompts and completions \cite{bedrock}. Microsoft Foundry offers Claude deployments hosted on Azure or on Anthropic's infrastructure \cite{foundry}. GitHub states that the Anthropic models in Copilot are hosted by Amazon Web Services, Anthropic and Google Cloud, under a zero data retention agreement with Anthropic that does not cover some models by default \cite{copilothosting}. Google Cloud's retention settings for Claude vary by model \cite{vertex}. A route chosen for this reason does not change the license; it changes the facts the license turns on. At low exposure, choosing or documenting a route is one more way to resolve a case without leaving Claude, which lowers $a$ in Eq.~\eqref{eq:portfolio}. A categorical rule keyed to the product name rather than the route would discard that option.

\paragraph{What procurement could ask for.} A buyer can request a release-specific inventory, the exact terms, a short account of transfers to subcontractors, and who can offer an alternative grant. An offer of indemnity may shift part of the financial risk but does not create redistribution rights. Similarly, a retained software bill of materials can establish what was shipped, not what an employee later pasted into a support session. For a bid with a delivery deadline, the relevant comparison is the extra effort to resolve this release versus the work to validate a substitute. The component with free access can still be the more costly choice; it can also be worth the review if substitution jeopardizes delivery.

\paragraph{Could a buyer simply ignore the license?} Detection runs mostly one way. A maintainer cannot see whether a customer's coding assistant read a covered file, and proving that a model was trained on particular code is hard. In a large evaluation, membership-inference attacks on language models performed barely better than random guessing on pretraining data \cite{duan}. More reliable detection requires planting long, distinctive sequences in advance and repeating them many times \cite{meeus}, or embedding a canary string that model developers are asked to filter out \cite{bigbench}. The license's force therefore rarely depends on a maintainer detecting a breach. It depends on the buyer's own compliance institutions, which record what they find: dependency scanners, software bills of materials, customer audits and due diligence in acquisitions. Non-compliance that escapes the licensor can still surface there, and under Section~2(d) only an unintentional breach cured within 30 days of written notice is reinstated, so a deliberate one forfeits the remedy the text offers \cite{mitnc}.

Some practices sit between compliance and evasion: removing the notices that Section~1 requires to be kept; rewriting covered code with an assistant and treating the result as unrestricted, although Section~1 subjects derivative works to the exclusion; or describing as an independent reimplementation work produced after the excluded system had read the original. We do not analyze how such practices could be carried out. Each converts a visible procurement cost into an undisclosed liability, and each is the kind of conduct a compliance function exists to prevent.

Ignoring the license is therefore not a fourth policy alongside those of Section~\ref{sec:portfolio}, but a bet whose cost arrives later and with uncertain probability. It plausibly matters most in the first regime, among small firms and informal purchases that our documents underrepresent, where it would make the effect on Claude smaller still. As exposure grows, an undisclosed liability spread across many repositories becomes harder to hold and easier to find, and firms with compliance functions have reason to replace it with an explicit rule, which raises $\kappa$. Weak detection by licensors thus shifts enforcement onto the institutions that standardize, consistent with the argument that the impact depends on classification more than on the license text.

\paragraph{Maintainers, competitors and the commons.} A maintainer may value an explicit refusal of permission or gain contributors who share that preference. The same decision can exclude a distribution channel or create a recurring queue of exception requests. An alternative commercial license could resolve a mismatch only if the relevant rights holders can offer it; the public text is not evidence that such an offer exists. A competitor may gain a bid when replacing a component is cheaper than changing an AI workflow. Alternatively, a competing AI provider may gain workload when the component is indispensable. Public research artifacts pose a further trade-off: restricting a provider's use of a benchmark can protect a publisher's chosen boundary while making it harder for other researchers to obtain like-for-like replications by that provider. These effects can coexist and need not have the same beneficiary.

\section{When would an enterprise leave Claude?}
\label{sec:portfolio}
For a firm already using Claude for development or research, each dependency decision belongs to a portfolio. Rewriting an adapter may be sensible once. Repeatedly rewriting adapters, maintaining private forks or obtaining exceptions across a portfolio may be less attractive than qualifying a second tool. The economically relevant variable is not the percentage of public repositories displaying a license. It is the share of the firm's \emph{own work} encountering a consequential, unresolved constraint; adoption among public projects matters only through that share (Eq.~\eqref{eq:adoption}). An infrequently used but indispensable scientific benchmark can outweigh dozens of interchangeable utilities. An independent use already cleared as proposed adds no exposure merely because Claude is present.

Compare three feasible policies over the same prospective renewal period: retain Claude and resolve issues at component level ($K$), keep Claude for unaffected work but qualify a second route for selected tasks ($H$), or move the specified development and research portfolio off Claude ($E$). Compare total future costs net of productivity benefits, omit common costs, and do not count past onboarding spend as recoverable. An option that cannot satisfy the actual rights or a binding tender is infeasible, not merely expensive. Switching models does not cure an independent requirement to distribute the component under an OSI-conforming license.

For a transparent comparison, hold the portfolio size fixed and let $x$ denote newly exposed, non-overlapping workflows of comparable weight. Write
\begin{equation}
 C_K(x)=ax,\qquad C_H(x)=F_H+bx,\qquad C_E(x)=F_E+cx.
 \label{eq:portfolio}
\end{equation}
Here $a$ is the marginal cost of keeping the preferred tool path, including the cheapest feasible component-level remedy. $F_H$ includes qualifying a second provider, governing two routes and validating their outputs; $b$ includes the ongoing productivity cost on rerouted tasks. $F_E$ includes retraining staff, revalidating integrations and the change in value of the default tool for the whole portfolio; $c$ captures residual per-workflow costs. A research lab should price revalidating benchmark comparability and experimental pipelines; a development team might instead price integration tests and retraining. Committed near-term payments can limit savings until renewal.

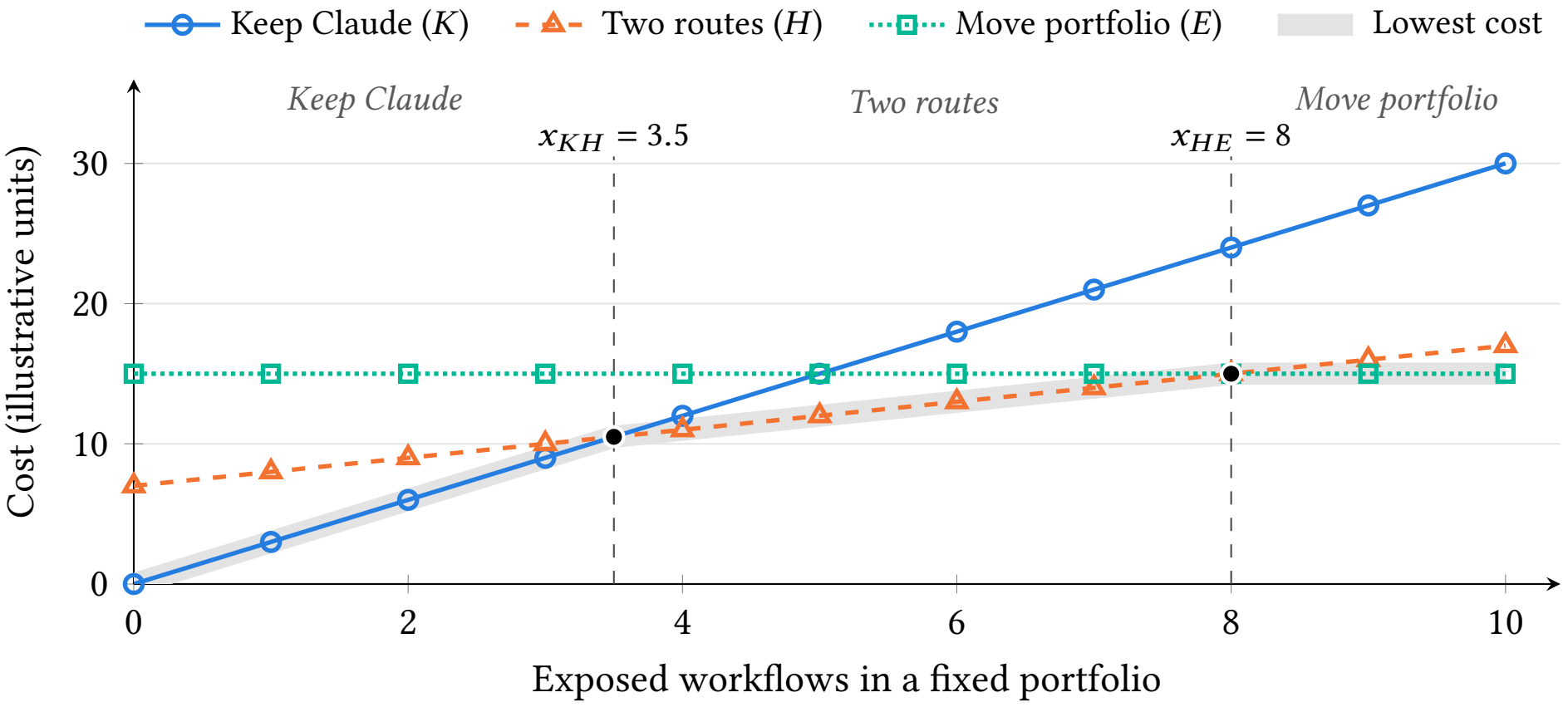
\begin{figure}[t]
\centering
\begin{tikzpicture}
\begin{axis}[width=.93\linewidth,height=5.6cm,axis lines=left,
 xmin=0,xmax=10.4,ymin=0,ymax=36,xtick={0,2,4,6,8,10},ytick={0,10,20,30},
 xlabel={Exposed workflows in a fixed portfolio},ylabel={Cost (illustrative units)},
 ticklabel style={font=\small},label style={font=\small},ymajorgrids=true,grid style={gray!20},
 legend columns=4,legend style={draw=none,font=\footnotesize,at={(0.5,1.04)},anchor=south,
  /tikz/every even column/.append style={column sep=8pt}}]
\addplot[gray!22,line width=5pt,forget plot] coordinates {(0,0) (3.5,10.5) (8,15) (10,15)};
\draw[gray!60!black,dashed] (axis cs:3.5,0) -- (axis cs:3.5,30.5);
\draw[gray!60!black,dashed] (axis cs:8,0) -- (axis cs:8,30.5);
\addplot[mitncKeep,line width=1pt,mark=o,mark size=2pt,mark options={solid,fill=white},domain=0:10,samples=11] {3*x};
\addlegendentry{Keep Claude ($K$)}
\addplot[mitncRoute,line width=1pt,dashed,mark=triangle,mark size=2.4pt,mark options={solid,fill=white},domain=0:10,samples=11] {7+x};
\addlegendentry{Two routes ($H$)}
\addplot[mitncMove,line width=1pt,densely dotted,mark=square,mark size=1.8pt,mark options={solid,fill=white},domain=0:10,samples=11] {15};
\addlegendentry{Move portfolio ($E$)}
\addlegendimage{gray!22,line width=5pt}
\addlegendentry{Lowest cost}
\addplot[only marks,mark=*,mark size=2.2pt,mark options={fill=black,draw=white,line width=.8pt},forget plot] coordinates {(3.5,10.5) (8,15)};
\node[font=\footnotesize,anchor=south,fill=white,inner sep=1pt] at (axis cs:3.5,30.5) {$x_{KH}=3.5$};
\node[font=\footnotesize,anchor=south,fill=white,inner sep=1pt] at (axis cs:8,30.5) {$x_{HE}=8$};
\node[font=\footnotesize\itshape,text=gray!70!black] at (axis cs:1.75,34.4) {Keep Claude};
\node[font=\footnotesize\itshape,text=gray!70!black] at (axis cs:5.75,34.4) {Two routes};
\node[font=\footnotesize\itshape,text=gray!70!black] at (axis cs:9.2,34.4) {Move portfolio};
\end{axis}
\end{tikzpicture}
\caption{The lowest curve (gray band) determines the cost-minimizing feasible choice. With the illustrative costs $C_K=3x$, $C_H=7+x$ and $C_E=15$ ($a=3$, $b=1$, $c=0$, $F_H=7$, $F_E=15$), the thresholds of Eq.~\eqref{eq:portfolio} are $x_{KH}=F_H/(a-b)=3.5$ and $x_{HE}=(F_E-F_H)/(b-c)=8$ (dashed lines, black dots). Labels in the top band name the cheapest policy in each interval: keeping Claude for 0--3 affected workflows, two routes for 4--7, and moving the portfolio for 9--10; at 8 the last two policies tie. The final paragraph of Section~\ref{sec:portfolio} describes how to estimate the parameters.}
\Description{Three cost curves over 0 to 10 exposed workflows. Keeping Claude rises steeply, two routes rises slowly from a fixed cost, and moving the portfolio is flat. Dashed vertical lines at 3.5 and 8 mark where the cheapest policy changes from keeping Claude to two routes and from two routes to moving the portfolio.}
\label{fig:portfolio}
\end{figure}

The organization chooses the lowest feasible cost, not the first pair of curves that cross. If $a>b>c$, $0<F_H<F_E$, and both changes occur inside the feasible exposure range, the hybrid policy has a strictly preferred interval when
\[
  x_{KH}=\frac{F_H}{a-b}
  \quad < \quad
  x_{HE}=\frac{F_E-F_H}{b-c}.
\]
Figure~\ref{fig:portfolio} marks both thresholds for one hypothetical set of parameters. If these thresholds coincide, there is no open hybrid interval. If the order reverses, a direct switch may dominate hybrid routing. If the exit threshold exceeds the firm's maximum possible exposure, it never becomes worthwhile to exit in this portfolio. Common reviews and shared substitutes can also reduce marginal costs as exposure grows; the linear form is the simplest one that shows how the thresholds arise.

\paragraph{A threshold is not inevitable.} If a blanket clearance covers every new use at negligible marginal cost, $a$ may be close to zero. If the alternative model cannot perform a critical scientific workflow, exit may never be feasible. Conversely, one hard-to-replace dependency can trigger routing review in a low-count portfolio. For heterogeneous firms the right comparison sums workflow-specific costs and shared costs once, grouping dependencies that use the same substitute. Distinct firm-level breakpoints can produce a smooth market-level change; neither a universal percentage nor a market-wide tipping point follows from Eq.~\eqref{eq:portfolio}.

\begin{figure}[t]
\centering
\begin{tikzpicture}
\begin{axis}[width=.93\linewidth,height=5.2cm,axis lines=left,axis on top,
 xmin=0,xmax=30,ymin=0,ymax=11,xtick={0,5,10,15,20,25,30},ytick={0,2,4,6,8,10},
 xlabel={Share of relevant components carrying MITNC and treated as constraining ($\kappa q$, \%)},
 ylabel={Exposed workflows ($x$)},
 ticklabel style={font=\small},label style={font=\small}]
\fill[mitncKeep!14] (axis cs:0,0) rectangle (axis cs:30,3.5);
\fill[mitncRoute!16] (axis cs:0,3.5) rectangle (axis cs:30,8);
\fill[mitncMove!18] (axis cs:0,8) rectangle (axis cs:30,11);
\addplot[black,line width=1pt,domain=0:30,samples=200] {10*(1-(1-x/100)^20)};
\addplot[black!55,line width=1pt,dashed,domain=0:30,samples=200] {10*(1-(1-x/100)^5)};
\addplot[only marks,mark=*,mark size=2pt,mark options={fill=black,draw=white,line width=.6pt}] coordinates {(2.13,3.5) (7.73,8) (8.25,3.5) (27.52,8)};
\node[font=\footnotesize,anchor=east] at (axis cs:3.6,6.4) {$n=20$};
\node[font=\footnotesize,anchor=north west] at (axis cs:16,5.2) {$n=5$};
\node[font=\footnotesize\itshape,text=gray!70!black,anchor=east] at (axis cs:29.6,1.75) {Keep Claude cheapest ($K$)};
\node[font=\footnotesize\itshape,text=gray!70!black,anchor=east] at (axis cs:29.6,5.0) {Two routes cheapest ($H$)};
\node[font=\footnotesize\itshape,text=gray!70!black,anchor=east] at (axis cs:29.6,10.5) {Moving the portfolio cheapest ($E$)};
\end{axis}
\end{tikzpicture}
\caption{Expected exposure from Eq.~\eqref{eq:adoption} for a portfolio of $N=10$ workflows that each rely on $n$ relevant components, against the thresholds of Figure~\ref{fig:portfolio} (shaded bands). Exposure stays in the keep-Claude band while few relevant components carry a constraining MITNC. Dots mark where two routes (2.1\% for $n=20$, 8.3\% for $n=5$) and moving the portfolio (7.7\% and 27.5\%) become cheapest. Components are assumed independent; parameter values are illustrative.}
\Description{Two rising, flattening curves of exposed workflows against the share of relevant components carrying a constraining MITNC, from 0 to 30 percent. The curve for 20 components per workflow rises steeply and crosses 3.5 workflows near 2 percent and 8 workflows near 8 percent. The curve for 5 components rises more slowly and crosses the same levels near 8 and 28 percent. Horizontal bands mark where keeping Claude, two routes and moving the portfolio are cheapest.}
\label{fig:adoption}
\end{figure}
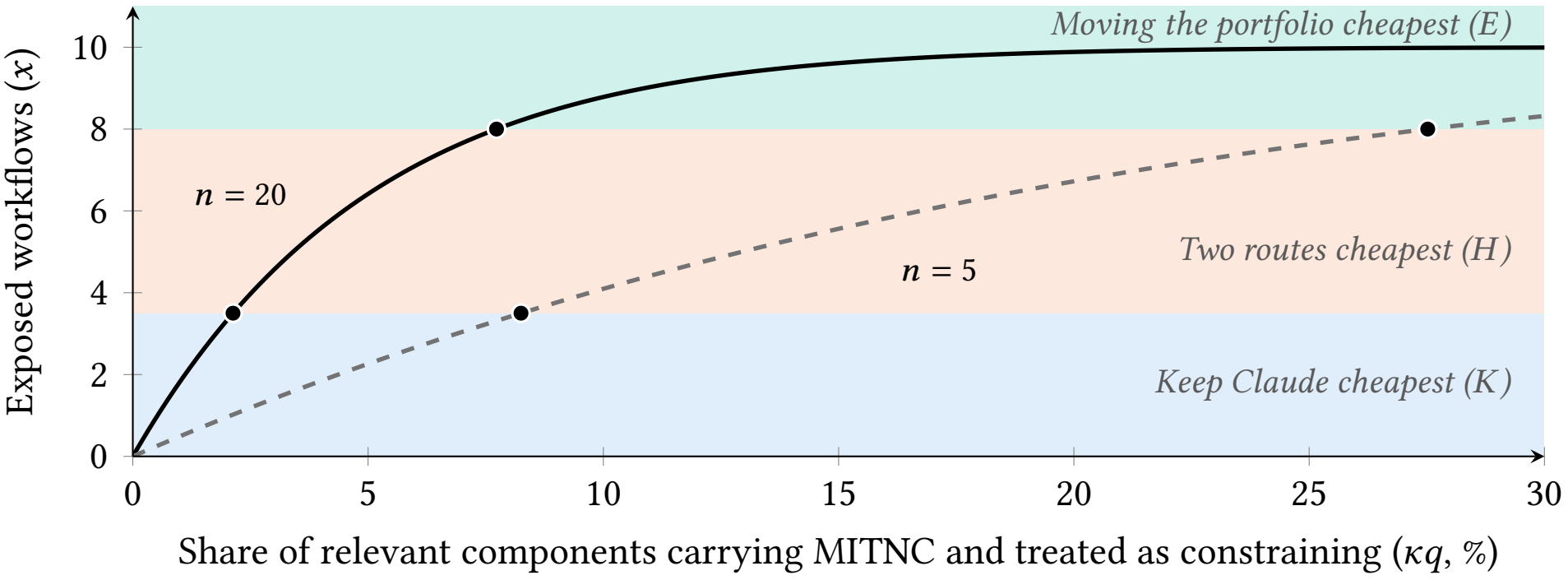

\paragraph{From adoption to exposure.} Suppose each workflow relies on $n$ components that could matter for its use, a share $q$ of such components carries MITNC, and a share $\kappa$ of those is treated as a consequential constraint for the firm's use, by the text or by the firm's own policy. If components are drawn independently, the expected number of exposed workflows in a portfolio of $N$ is
\begin{equation}
 x=N\bigl[1-(1-\kappa q)^{n}\bigr].
 \label{eq:adoption}
\end{equation}
While $\kappa q n$ is small, exposure is roughly $N\kappa q n$ and stays below the first threshold: the buyer keeps Claude and resolves cases one at a time. As adoption grows, exposure rises quickly, and firms whose workflows rely on many components reach the thresholds of Eq.~\eqref{eq:portfolio} sooner. Figure~\ref{fig:adoption} combines the two with the illustrative values of Figure~\ref{fig:portfolio}. With $N=10$ and 20 relevant components per workflow, two routes become cheapest at an effective share $\kappa q$ of about 2\% and moving the portfolio at about 8\%; with five components, at about 8\% and 28\%. Independence keeps the formula simple. A single dependency shared by many workflows makes exposure lumpier, and adoption concentrated in projects outside the firm's dependency graph adds nothing.

\paragraph{Why standardization matters.} The factor $\kappa$ is where standardization enters. The text leaves a firm's independent use of Claude for its own purposes in place, so under case-by-case review many covered components impose no constraint and $\kappa$ is small. If the license becomes a recognized identifier that scanners flag and internal policies treat categorically, as the decisions in Section~\ref{sec:precedents} did for other licenses, $\kappa$ can approach one. The clause naming Claude Code (Section~\ref{sec:mit}) is where this choice is made: under the narrow reading, covered components constrain only the uses the text reaches; under the broad one, every repository that contains covered code is closed to the product. A rule that Claude may not be used on any repository containing an MITNC component would constrain workflows the text itself allows. Standardization can also work the other way: a widely accepted reading that clears independent use would lower both $\kappa$ and the review cost $a$. Which way it goes is an empirical question. In Eq.~\eqref{eq:adoption} $\kappa$ and $q$ enter only as a product, so the effect on Claude depends on classification as much as on the number of adopting projects; the next paragraphs give reasons to expect classification to move first and state this as a testable hypothesis.

\begin{table}[t]
\caption{Adoption snapshot, 23 December 2026 (Pacific time), four days after release. Rows count different units and are not comparable. Where two values are shown, the first is from the snapshot analyzed in the text and the second from a count at 23:42 the same evening.}
\label{tab:snapshot}\small
\begin{tabularx}{\linewidth}{@{}>{\raggedright\arraybackslash}p{.36\linewidth}rY@{}}
\toprule Measure & Count & What is counted\\\midrule
Stars on the license repository & ${\approx}$23,400 / 23,662 & Accounts that starred it: attention, not use\\
Files mentioning \texttt{MITNC-1.0} & 24,736 & Files on default branches, including per-file SPDX identifiers\\
Files mentioning \texttt{LicenseRef-MITNC} & 16,032 & Files, as above\\
Files mentioning the license title & 12,368 & Files, including README mentions and copies\\
Files named LICENSE containing the title & 4,216 / 4,280 & About one per project\\
Distinct repositories among the first 1,000 LICENSE files & 893 & Non-fork; 178 with at least 10 stars, 47 with 100, 10 with 1,000; 823 created before release\\
Manifests declaring MITNC in the license field & 699 & \texttt{package.json}, \texttt{pyproject.toml}, \texttt{setup.py}, \texttt{Cargo.toml}; 688 package names\\
Packages whose latest release declares MITNC & 32 & Releases on npm (3), PyPI (29) and crates.io (0)\\
Highest weekly downloads among them & ${\approx}$3,800 & 31 packages with data; \texttt{express} ${\approx}$222 million, \texttt{requests} ${\approx}$350 million\\
\bottomrule\end{tabularx}
\end{table}

\paragraph{Adoption at the snapshot.} Table~\ref{tab:snapshot} records adoption on 23 December 2026, four days after the license repository was created. Its rows count different units, and only some bear on the model. GitHub-wide code search returns more than ten thousand files that mention the license or its identifiers, but it counts files, not projects: a repository that puts an SPDX identifier in every source file contributes many matches, and README mentions and copies count too. Files named LICENSE come closer to one per project. The code-search API returns at most 1,000 of them; those came from 893 distinct repositories, forks excluded, of which 823 were created before the license was published, so most adopters relicensed existing projects. For relicensed projects, earlier releases were distributed under their previous terms and can serve as a base for substitution (Section~\ref{sec:precedents}). Stars indicate attention rather than dependency use. The rows that bear most directly on $q$ are the last three, because a license enters dependency graphs through published releases. Of 688 package names whose manifests declared MITNC, 32 had a latest release on npm, PyPI or crates.io that declared it; the rest had not published a release under it or shared a name with an unrelated package. Download data were available for 31 of them, and the most downloaded had about 3,800 downloads in the preceding week, nearly five orders of magnitude below \texttt{express} and \texttt{requests}. Dependent counts were not available from deps.dev for these releases. At the snapshot, adoption was concentrated in small and relicensed projects, and $q$ among widely installed components was close to zero. This is consistent with most enterprise portfolios lying in the low-exposure region of Figure~\ref{fig:adoption}; confirming it requires firms' own dependency inventories, which no public count observes. Counts like these change by the hour, as the rows with two values show, so the argument below rests on signposts rather than on any count.

\paragraph{Can adoption reach the second regime?} The argument is conditional, so it needs a view on whether adoption can move from the first regime to the second. The forces differ across the dependency graph. For an individual maintainer, adoption costs a file change and may bring attention, and in the snapshot most adopters had relicensed existing projects within days. The components that enterprise portfolios rely on most are disproportionately hosted by foundations whose rules decide by the label. CNCF projects accept dependencies under Apache-2.0 or an allowlist of permissive licenses without review, and anything else needs a Governing Board exception \cite{cncf}; Apache excludes licenses that are not OSD-compliant \cite{asf}; Debian's guidelines exclude licenses that discriminate against persons or groups \cite{dfsg}. A foundation-hosted project therefore cannot adopt MITNC for its own code, and its maintainers have reason to avoid MITNC dependencies. Relicensing an established project also meets contributors' earlier code, which arrived under MIT with notices that must be preserved; how far a maintainer can narrow rights in that code is unsettled. These forces cap $q$ among the most-used components. We therefore state as a hypothesis that, if the second regime arrives, it will come through $\kappa$ before it comes through adoption by core infrastructure. A dated snapshot can record signposts for each route as they appear. Signposts for $q$: a package with a million or more weekly downloads, or a project hosted by a major foundation, adopts the license; MITNC components appear in firms' dependency inventories as more than isolated cases. Signposts for $\kappa$: a widely used license scanner assigns the identifier a restrictive default; a foundation or standards body classifies it on its license list; an enterprise policy publicly adopts the broad reading of the clause naming Claude Code; variants copy the template and name other providers (Section~\ref{sec:extension}). The hypothesis fails if the signposts for $q$ appear first. Both kinds can be observed before any effect shows up in sales, and new counts change which signposts have appeared, not the argument.

\paragraph{How to test the threshold.} Add a separately powered portfolio vignette to the single-component study: hold the total number and type of workflows fixed, randomize the fraction encountering an unresolved constraint, and independently vary substitute availability and the proximity of renewal. Offer all three policies plus no feasible option, randomize their order, and record projected workload share routed elsewhere separately from intended contract nonrenewal. Test whether switching increases with exposure, whether hybrid routing dominates at intermediate levels, and whether cheap substitutes shift the decision toward retaining Claude. Compare a smooth exposure-response model with a prespecified segmented alternative on held-out organizations; report uncertainty and do not report a cutoff if it is weakly identified. Field validation needs the pre-decision inventory and actual renewal decisions of initially active Claude customers. Exposure measured only after a buyer has removed dependencies would systematically understate what prompted the change. Repeating the adoption snapshot over time, restricted to packages that enterprise dependency graphs actually include, would estimate $q$ for real portfolios; observing how scanners and internal policies classify the license would estimate $\kappa$.

\section{Effects on Anthropic: three different denominators}
\label{sec:anthropic}
\paragraph{Access to inputs.} The direct textual consequence is the absence of permission from this instrument for an excluded actor. Its economic significance depends on a counterfactual: would the company have selected the work, and is there an alternative source, permission or adequate substitute? A benchmark never considered for a provider's evaluation pipeline can be unavailable under the license without displacing a single evaluation. A unique test set needed to reproduce a published comparison could instead require a separate agreement, substitute test, or narrower comparison. The relevant denominator is otherwise-eligible inputs, not public repositories. Mirrors and forks of one work should not be counted as independent losses of utility. Section~1 extends the reach beyond direct collection: any redistribution, sublicense or derivative work, ``including trained weights, datasets, or benchmarks derived from the Work,'' must remain subject to Section~2 \cite{mitnc}. If that clause binds, a third-party code corpus that includes covered files, a benchmark assembled from them or an open-weight model trained on them would carry the exclusion, and the provider would need to screen what it obtains from others, not only what it crawls. Whether trained weights are a derivative work is unsettled, and a curator may simply drop MITNC files to keep a corpus usable by everyone. The legal weight of the channel also varies by jurisdiction (Section~\ref{sec:mit}): where training is fair use or falls under a statutory exception, the absence of a grant may not by itself prevent it. Each of these effects is small while few works carry the license. A corpus with a handful of covered repositories can be filtered cheaply; one in which covered code is common forces a choice between filtering and excluding the provider.

\paragraph{Cost of identifying covered material.} Checking versioned exclusions, resolving missing provenance and recording decisions can consume effort even when no useful training item is lost. Conversely, a provider that already sets aside unknown-license material might handle an additional identifier at little marginal cost. Studies of dataset provenance and changing web consent signals establish why tracing sources is a substantive problem, not what any named company has ingested \cite{audit,consent}. The denominator here is candidate items or releases screened. A first measure would be incremental reviewer minutes per resolved item relative to comparable custom terms, stratified by duplicate and mixed provenance. In the European Union, identification is not optional for providers of general-purpose models: the AI Act requires a policy to identify and comply with Article~4(3) reservations \cite{aiact}. If license files of this kind count as such reservations, the screening cost grows with adoption whether or not any maintainer sues.

\paragraph{Commercial demand.} A customer might keep Claude and replace a dependency, keep the dependency and switch one workload, obtain additional permission, or change neither. Moving a workload is not necessarily canceling a prepaid seat or reducing an existing spending commitment. Conversely, a lost bid for a customer integration could matter even if no training input is removed. For sales effects the denominator should be eligible opportunities or renewals, not files in a data pipeline. Under MITNC-1.0, work that leaves Claude can go to a competing provider; Section~\ref{sec:extension} discusses how that would change if the competitor were named too. Attributing revenue requires a contractual or billing outcome and a credible alternative scenario. A count of repository stars supplies neither.

The commercial terms examined state that Anthropic may not train models on customer content from the covered services. Published retention guidance distinguishes API processing, exceptions, individually agreed arrangements, and products that save sessions \cite{terms,retention}. Neither document alone determines whether a particular transfer is authorized by the originating license. No training, no retention and no processing are three different propositions. Product, deployment route, contractual counterparty, purpose and any separate data-sharing agreement belong in the review. A conclusion about a direct commercial contract does not automatically extend to a consumer account, reseller or separately negotiated enterprise arrangement.

\paragraph{Research and reputation.} For a provider conducting its own safety evaluation, an unavailable benchmark might narrow comparison coverage rather than lower model quality. Counting a missing evaluation as a failed test would bias a leaderboard. A provider might also clarify its documentation or offer a procurement assurance without changing the service; that could resolve a buyer's concern without generating a visible migration. Negative publicity, a change in buyer trust, a corpus exclusion and a product cancellation are not interchangeable reputational or financial measures. No document analyzed reports a buyer decision or provider-side outcome that would estimate an effect on Anthropic's revenue, model quality or market share; Section~\ref{sec:measuring} specifies the observations that would.

\paragraph{What the provider controls.} Several levers lie with Anthropic, and each acts on a parameter of Section~\ref{sec:portfolio}. Excluding covered works from training and evaluation pipelines removes the basis for a claim at the cost of identification, which is small while few works carry the license. Publishing a reading of Section~2(c), for example that a customer's use of Claude Code on its own repositories is the customer's use, would address the question raised in Section~\ref{sec:mit} and could lower $\kappa$ if buyers' counsel accept it. The commercial terms already contain an indemnity: Anthropic will defend customers against certain third-party claims concerning their paid use of the services, but the obligation does not apply to the extent a claim arises from inputs or other data the customer provides \cite{terms}. A claim based on covered code that a customer sends is therefore not obviously within it, and a targeted assurance would be a separate step. Routes that keep prompts away from Anthropic (Section~\ref{sec:procurement}) also let cautious buyers keep Claude. None of these levers changes the license. Each lowers the cost of keeping Claude, each becomes more valuable as adoption grows, and whether the provider uses them is part of what decides which regime prevails.

\paragraph{Scale.} Each channel grows with adoption, and they compound. At the adoption observed in the snapshot, few otherwise-eligible inputs are withheld, screening adds one identifier, and few buyers face repeated constraints. Under widespread adoption, the share of new code, research and benchmarks unavailable to the provider grows at the same time as more enterprise portfolios cross switching thresholds. Categorical standardization would add a channel the text does not require: internal policies stricter than the license, which would move work away from Claude even where the grant does not reach. The analysis establishes what the magnitude of all three depends on: adoption and classification, not the license text alone. Section~\ref{sec:measuring} sets out how to measure it.

\section{Relation to prior research}
Lerner and Tirole analyze how project characteristics and community preferences shape license choice \cite{lerner}. Meloca et al.\ investigate non-OSI-approved licenses using repository histories and developer surveys \cite{meloca}. Selection into a license matters here: a maintainer who explicitly names a provider may already avoid that provider, as may the surrounding community. Comparing adopting with non-adopting repositories without pre-adoption behavior risks treating those prior preferences as an effect of the license.

Alspaugh et al.\ show why heterogeneous licenses must be analyzed in the context of the system that combines the components \cite{alspaugh}. MITNC provides a reason to extend that analysis beyond software architecture: changing the beneficiary of a contractor's work can change the grant even with identical code and deployment. Studies of AI data provenance and changing restrictions on web sources address a different stage of the supply chain \cite{audit,consent}. Our question is whether documenting the freedom to change future service providers matters more to a buyer than the loss of access to a particular file matters to a model developer. Because MITNC was released days before our snapshots, no prior study examines it. Our contribution is to separate the channels through which a provider-specific license reaches the provider, to link adoption and classification to an AI customer's switching decision through Eqs.~\eqref{eq:portfolio} and~\eqref{eq:adoption}, and to specify how each channel can be measured.

\section{Measuring effects beyond the documents}
\label{sec:measuring}
Two complementary studies would test these claims. A randomized study can identify effects on a stated decision, not on closed sales. A prospective intake register can capture actual decisions, but it cannot by itself separate licensing from the characteristics of the component and its maintainers.

\paragraph{Study A: a controlled procurement decision.} Recruit practitioners who specified, reviewed or approved a third-party component for business use in the preceding year. Record role, authority, pre-existing open-source policy and Claude use before assignment. Hold functionality, price, support, supplier reputation and deadline constant. Cross two operative texts (MIT or MITNC) with two presentation conditions (neutral heading or actual license heading); in the neutral condition suppress identifying headers, including the SPDX line, but retain all operative language and the named party in the body. Disclose that the neutral displays are study extracts. Randomize independently between internal offline use and delivery to an onward distributor. Each participant sees one offer. This yields eight profiles; it neither invents a license called MIT nor disguises the excluded entity inside a clause.

The primary outcome is first-pass approval \emph{without an exception} for the stated use. A request for review, a requirement for separate rights, replacement and rejection are distinct secondary responses. Ask separately whether the buyer would change the component or AI service; allow both, neither and undecided. Compare neutral-heading MITNC with neutral-heading MIT, standardizing equally across the two deployments. Estimate risk differences and report interval estimates. The within-MITNC contrast between actual and neutral headings estimates the additional effect of showing the identifiers while keeping operative content fixed. The analogous MIT contrast captures recognition of standard MIT. This design does not isolate antipathy toward a particular company from other substantive differences between the two texts. A separate wording-matched design that varied only the named party would answer that narrower question.

Assign within role strata and use one respondent per organization where feasible; otherwise assign at organization level and account for clustering. Before recruitment, specify the smallest difference a buyer would consider decision-relevant, size the study for its primary contrast, and register exclusions and analysis. If the attainable sample is too small for precise interactions, prioritize the primary contrast. Preserve abstentions; report both their frequency and sensitivity to their treatment. Do not collect employer names or live contracts in free text. Obtain the appropriate ethics determination and participant consent before fieldwork.

\paragraph{Study B: prospective intake records.} With consenting partners, record all eligible new component requests over a fixed window, including those withdrawn before counsel is involved. Record component version, policy, deployment route, request and decision dates, exception status, final component choice and any independently documented tool change. Compare MITNC with ordinary MIT and with other nonstandard licenses. Match within organization, deployment type, criticality and calendar period; document component quality, supplier maturity and substitutes as alternative explanations. An open request at the end of the window is censored, not rejected. Report the number reaching each stage, approval over all eligible requests, and time to decision with open cases retained. Delays among cases escalated to counsel are not the rejection rate among all requests. Covert non-compliance never reaches an intake register. A survey can estimate its prevalence without identifying any respondent through a randomized response design, in which a private random device decides whether the respondent answers the sensitive question or its complement \cite{warner}; the estimate is aggregate and noisier than a direct answer, and should be reported as such.

\paragraph{What would change the interpretation?} If decisions are similar under neutral headings but diverge under actual headings, recognition or salience deserves attention independently of operative scope. If routing evidence resolves most initial escalations, review delay should not be reported as permanently lost business. If buyers replace the dependency rather than the AI service, procurement friction is real but does not demonstrate customer loss for Anthropic. For provider-side effects, absent a denominator of otherwise-used inputs or a partner able to document substitutions, the outcome is unmeasured, not zero.

\section{Discussion: what if MITNC also named OpenAI?}
\label{sec:extension}
The analysis so far concerns MITNC-1.0 as published. This section extends the model to a hypothetical later version that also excludes OpenAI, whose products include ChatGPT. No published license did so as of 23 December 2026; the extension isolates which channels scale with a second name and which do not. If such a text followed \S2(a), the exclusion would attach to a company and the entities it controls rather than to a product name, and it would reach a buyer only through new releases and upgrades.

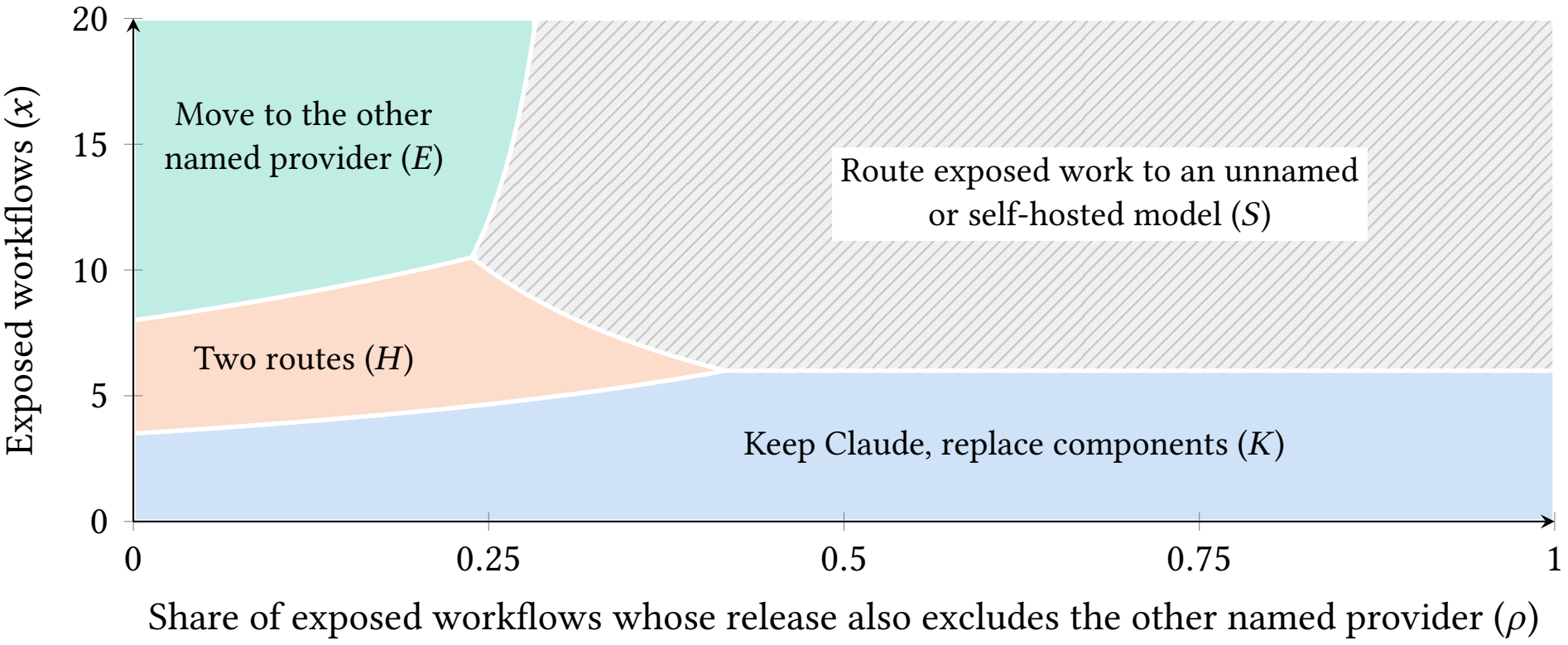
\begin{figure}[t]
\centering
\begin{tikzpicture}
\begin{axis}[width=.93\linewidth,height=5.6cm,axis lines=left,axis on top,
 xmin=0,xmax=1,ymin=0,ymax=20,xtick={0,0.25,0.5,0.75,1},ytick={0,5,10,15,20},
 xticklabel style={/pgf/number format/fixed},
 xlabel={Share of exposed workflows whose release also excludes the other named provider ($\rho$)},
 ylabel={Exposed workflows ($x$)},
 ticklabel style={font=\small},label style={font=\small}]
\addplot[fill=mitncKeep!22,draw=white,line width=1pt] table[x=rho,y=x] {figures/region-K.dat} -- cycle;
\addplot[fill=mitncRoute!25,draw=white,line width=1pt] table[x=rho,y=x] {figures/region-H.dat} -- cycle;
\addplot[fill=mitncMove!25,draw=white,line width=1pt] table[x=rho,y=x] {figures/region-E.dat} -- cycle;
\addplot[fill=gray!12,draw=none] table[x=rho,y=x] {figures/region-S.dat} -- cycle;
\addplot[pattern=north east lines,pattern color=gray!45,draw=white,line width=1pt] table[x=rho,y=x] {figures/region-S.dat} -- cycle;
\node[font=\footnotesize] at (axis cs:0.62,3) {Keep Claude, replace components ($K$)};
\node[font=\footnotesize] at (axis cs:0.12,6.4) {Two routes ($H$)};
\node[font=\footnotesize,align=center] at (axis cs:0.12,15.2) {Move to the other\\named provider ($E$)};
\node[font=\footnotesize,align=center,fill=white,inner sep=2pt] at (axis cs:0.68,13) {Route exposed work to an unnamed\\or self-hosted model ($S$)};
\end{axis}
\end{tikzpicture}
\caption{Cheapest policy by exposure and overlap, with the parameters of Figure~\ref{fig:portfolio} and a hypothetical unnamed route ($F_S=12$, $s=1$). The left edge ($\rho=0$, MITNC-1.0 as published) reproduces Figure~\ref{fig:portfolio}. As $\rho$ rises, moving to the other named provider leaves the plotted range near $\rho\approx0.28$ and two routes near $\rho\approx0.42$; keeping Claude stays cheapest up to 6 exposed workflows instead of 3.5, and higher exposure goes to the unnamed route.}
\Description{A region map with overlap share on the horizontal axis from 0 to 1 and exposed workflows on the vertical axis from 0 to 20. At zero overlap, keeping Claude, two routes and moving to the other named provider are cheapest at low, middle and high exposure. As overlap rises, the two-routes and move regions shrink and vanish, the keep-Claude region grows to six workflows, and a hatched region for an unnamed or self-hosted route covers high exposure.}
\label{fig:overlap}
\end{figure}

Not every channel scales with a second name. A component under MITNC-1.0 already fails criterion~5 of the Open Source Definition, so a buyer with a binding open-source requirement is in the same position as before. Provider-side inputs scale directly: each named developer loses the grant for covered work, while unnamed developers keep it. The largest change is in routing, which the model of Section~\ref{sec:portfolio} captures with one extra parameter. Let $\rho$ be the share of exposed workflows whose release also excludes the provider the buyer would otherwise route to. For those workflows, rerouting gains nothing and the component-level remedy $a$ still applies, so $C_H=F_H+[b(1-\rho)+a\rho]x$ and $C_E=F_E+[c(1-\rho)+a\rho]x$. Both thresholds scale by $1/(1-\rho)$:
\[
 x_{KH}(\rho)=\frac{F_H}{(a-b)(1-\rho)},\qquad x_{HE}(\rho)=\frac{F_E-F_H}{(b-c)(1-\rho)}.
\]
At $\rho=1$, neither routing to nor moving to the other named provider can pay. A fourth policy, sending exposed work to an unnamed hosted provider or a self-hosted model at cost $C_S=F_S+sx$, does not depend on $\rho$. Figure~\ref{fig:overlap} maps the cheapest policy.

\paragraph{Would the impact be larger?} It depends on whose impact. For buyers, yes: because $C_H$ and $C_E$ rise with $\rho$ while $C_K$ and $C_S$ do not, the minimum cost cannot fall, and the cheapest escape from high exposure, switching to another leading provider, closes. For Anthropic, the competitive channel weakens. Under MITNC-1.0, a buyer's cheapest response to high exposure can move work to a named competitor; with overlap, that diversion disappears, and work that still leaves goes to unnamed providers and self-hosted models instead. Being one of two named providers can therefore be less damaging competitively than being the only one, even if more work is affected in total. One offsetting force appears in Section~\ref{sec:precedents}: when a restriction affected several large firms at once, as with Redis, cloud providers were among the named supporters of a permissive fork \cite{valkey}. Two named AI providers would share an incentive to support substitutes, which would lower $a$. The extension sharpens the main result for MITNC-1.0 as published: because Claude is the only named provider, the move to a competitor stays open, so the impact of standardizing the current text falls on Claude in particular.

\section{Validity and conclusion}
Public policy documents favor organizations with established compliance processes. Informal purchases, silent substitutions, small firms and negotiated contracts are underrepresented, and covert non-compliance is unobserved in our sources by construction. These gaps lean one way: they are the settings in which ignoring the license is most likely (Section~\ref{sec:procurement}), so they would make the effect in the first regime smaller rather than larger. Publicity around a novel name may influence early responses. Prevalence estimates would need to distinguish released packages from templates, archived copies and forks; our snapshots count files, repositories, declared releases and registry downloads, not installations inside firms, and they fix one date. Our legal observations describe texts and first-instance rulings; they are not legal advice and do not predict how a court would treat MITNC. The analysis establishes decision rules and their conditional consequences; their population frequency is what the studies of Section~\ref{sec:measuring} would estimate.

MITNC changes who receives a grant, not whether independent customers may choose Claude. Whether a buyer must act depends on which right it needs and what material travels to whom; a buyer needing unrestricted onward distribution has a reason to substitute even without AI. Our main conclusion is conditional on scale. While few of the components that firms rely on carry the license, which the early snapshot is consistent with, buyers can resolve constraints one component at a time and the effect on Claude's enterprise customers is likely limited. If the license is widely adopted, or standardized into categorical rules, repeated constraints can make routing work away from Claude or leaving it cheaper than resolving each case, and the impact on Claude could be major. Earlier restrictive licenses show forces on both sides: gatekeepers can exclude a component by its label before any use is examined, while a maintained fork can make replacing the component cheap enough that buyers keep their AI tool. Several forces favor the first regime: foundation and distribution rules discourage adoption by the components firms rely on most, repository-level exclusions and alternative routes let buyers keep Claude case by case, and where a label rule binds, the response is to replace the component rather than the AI provider. We hypothesize that the second regime would arrive through standardization---scanner defaults, institutional classification and a broad reading of the clause that names Claude Code---before adoption by core infrastructure; the signposts of Section~\ref{sec:portfolio} make this testable as events occur, whatever the counts are on a given day. Legal enforceability matters most for the training channel, where it varies by jurisdiction; procurement rules apply to the label regardless. Because licensors can rarely detect a breach, enforcement in practice falls to buyers' compliance institutions, which is a further reason the impact depends on standardization. For Anthropic, forgone inputs, displaced workloads and lost sales require separate observations. A useful impact study records what changed---the component, the provider, the terms, or nothing---and tracks adoption and classification over time. Where the threshold lies belongs to a particular buyer and time horizon, not to a universal share of repositories.

\begin{acks}
\textit{Competing interests:} The authors declare no competing interests. They have no financial or other relationship with Anthropic, with the MITNC project or its publisher, or with any other party that has a stake in the outcomes analyzed here, and the paper takes no position for or against the license.
\textit{Funding:} This work received no funding from any source, including Anthropic or any other developer of proprietary AI models.
\end{acks}
\bibliographystyle{ACM-Reference-Format}
\bibliography{references}
\clearpage
\appendix
\section{Procurement worksheet and coding examples}
The following worksheet is for a single release and proposed deployment. A legal review request, a change in technical routing and a decision to stop buying a product should be entered as different events, even if they occur on the same day.

\noindent\begin{tabularx}{\linewidth}{@{}p{.24\linewidth}Y@{}}
\toprule Field & Entry to retain\\\midrule
Unit and policy & Pseudonymous request ID, component version, review date, mandatory tender condition or discretionary policy, and whether a separate grant is available.\\
Material and route & Files, snippets or unrelated facts; internal execution, hosted inference, support attachment or redistribution; origin and destination of covered material.\\
Actor and purpose & Independent buyer, subcontractor, or named provider; intended beneficiary; facts still needed to establish identity or control.\\
First review & Approve as submitted, request evidence, require an exception, decline, or undecided. Record the actual reason, not just the license label.\\
Final outcome & Component retained/replaced; provider unchanged, workload moved, contract changed, or unobserved. Keep partial and unresolved cases.\\
Time and burden & Elapsed business days, active reviewer time and engineering rework as separate quantities. Record missing cost rather than assigning zero.\\
\bottomrule
\end{tabularx}

\paragraph{Two coding checks.} (1) Counsel asks for a dependency inventory; the buyer later approves the original component and renews its existing Claude contract. Code an escalation and a later approval, not a lost sale. (2) A vendor removes the component to meet an onward-distribution requirement. The buyer's AI service is not recorded. Code component substitution and unknown provider outcome, not provider retention. These hypothetical checks prevent a change to one product from being silently assigned to another.
\end{document}